\documentclass[trackchanges,twocolumn]{aastex701}

\usepackage{subfig}
\usepackage{graphicx}
\usepackage{subcaption}
\usepackage{hyperref}
\usepackage{amsmath,amssymb}
\usepackage{cleveref}
\usepackage{tikz}
\usepackage{subcaption}
\usetikzlibrary{arrows.meta}
\begin{document}

\title{The Parametric Decay Instability vs. Wave Damping In Alfvénic Turbulence}

\author[orcid=0009-0008-4918-3852]{Gustav Larsson}

\affiliation{Deutsches Elektronen-Synchrotron DESY, Platanenallee 6, 15738 Zeuthen, Germany}
\affiliation{Institute fur Physik und Astronomie Universitat Potsdam, Golm Haus 28, D-14476 Potsdam, Germany}
\email[show]{Gustav.larsson@desy.de}  

\author[orcid=0000-0003-2560-8066]{Huirong Yan} 

\affiliation{Deutsches Elektronen-Synchrotron DESY, Platanenallee 6, 15738 Zeuthen, Germany}
\affiliation{Institute fur Physik und Astronomie Universitat Potsdam, Golm Haus 28, D-14476 Potsdam, Germany}
\email[show]{huirong.yan@desy.de}

\begin{abstract}

We study the evolution of Alfvén waves in the presence of MHD turbulence, which is susceptible to both the parametric decay instability (PDI) and nonlinear damping. Our results demonstrate that both the PDI growth and nonlinear turbulence damping contribute to the decay of injected mother-wave in the case of sub-Alfvénic turbulence with $M_A <  0.2$, while the contribution from PDI becomes negligible only for sufficiently high Alfvénic Mach numbers. We also find that both the growth rate and duration of PDI decrease almost linearly with increasing turbulence intensity. Furthermore, we investigate the influence on the reconfiguration of the background turbulence. Our results disclose substantial generation of fast modes alongside generation of slow modes, particularly in the case of continuous wave injection through the interaction with background turbulence.

\end{abstract}


\section{Introduction} 

Alfvénic perturbations is ubiquitous throughout our magnetized universe due to their fundamental nature in plasmas \citep{Tu_Pu_Wei_1984,Goldreich_Sridhar_1995,Zank1992,Lazarian_Beresnyak_Yan_Opher_Liu_2009,Schekochihin_Cowley_Dorland_Hammett_Howes_Quataert_Tatsuno_2009,zhaoetal2021}.
Propagating Alfvén waves are subject to both wave damping and various instabilities ranging from kinetic instabilities to parametric and nonlinear instabilities. 
In particular,  Alfvén waves propagating in turbulence, which is pervasive in large scale space systems, are subjected to both turbulence damping \citep{Yan_Lazarian_2002,Farmer_Goldreich_2004,Beresnyak_Lazarian_2008} and the Parametric decay instability (PDI). The PDI is the decay of a finite amplitude circular  Alfvén wave into a forward compressive slow mode and a backward propagating Alfvén wave \citep{1963SPhD....7..988G, 1978ApJ...219..700G, 1978ApJ...224.1013D}. It has been proposed and investigated as an underlying mechanism for various astrophysical and laboratory phenomena ranging from solar coronal heating \citep{DelZanna_Matteini_Landi_Verdini_Velli_2014} to the reduction of cross helicity \citep{Inhester_1990} and fast-mode wave damping in tokamaks \citep{Lee_Peebles_Jaeger_Doyle_Luhmann_Petty_Pinsker_Prater_Rhodes_1998,Oosako_Takase_Ejiri_Nagashima_Adachi_Kasahara_Yamada_Watanabe_Tojo_Kainaga_etal._2009} as well as an underlying mechanism for the presence and generation of slow modes in the solar wind \citep{Barnes_1979,Howes_Bale_Klein_Chen_Salem_TenBarge_2012,Yao_He_Tu_Wang_Marsch_2013,SHI_XIAO_LI_WANG_WANG_LI_2015}. 
In this paper we will investigate Alfvén wave damping by quantifying the competition of the damping by the PDI to that of turbulent wave damping under different levels of forced impulsive turbulence. Further more, we also look at how the PDI might act as a generator of turbulence by looking at how it affects the turbulent background. We also investigate the growth rate of PDI in driven turbulence and comparing it with previous results in decaying turbulence \citep{Shi_Li_Xiao_Wang_2017}. The manuscript is organized as follows. Section 2 describes the numerical simulation setup. Section 3 presents and discusses the main simulation results. Finally, Section 4 summarizes our main conclusions.

\section{Simulation Setup}

\begin{figure*}[t!]
    \centering
    \begin{tikzpicture}
        \node[anchor=south west, inner sep=0] (img) at (0,0)
        {\includegraphics[width=0.49\linewidth]
        {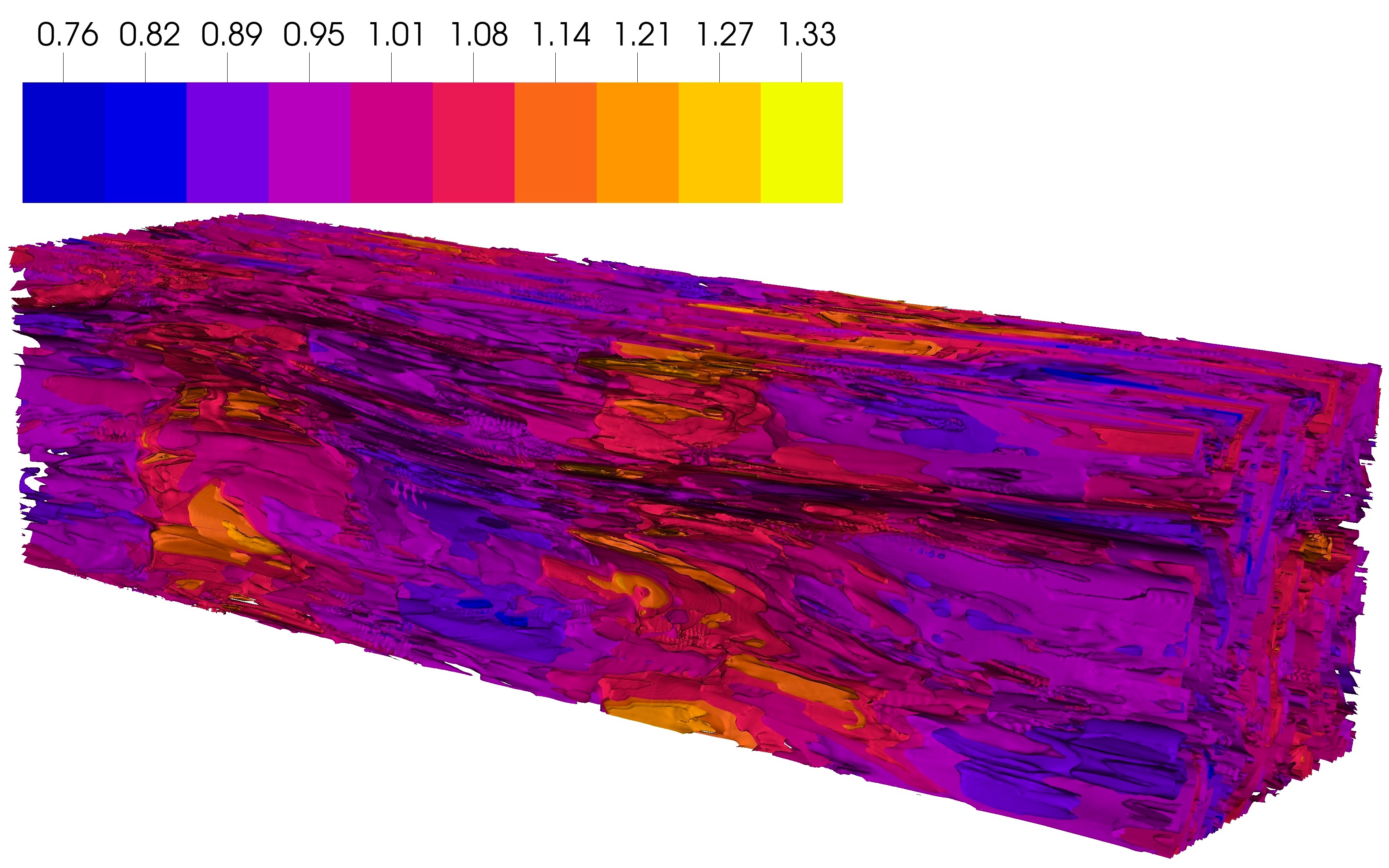}};

        \begin{scope}[shift={(img.south west)},
              xshift=0.9cm, yshift=0.4cm]

    \draw[-{Stealth}, thick]
        (0,0) -- (0.8,-0.15) node[right] {$x$};

    \draw[-{Stealth}, thick]
        (0,0) -- (0,0.9) node[above] {$y$};

    \draw[-{Stealth}, thick]
        (0,0) -- (-0.65,-0.18) node[left] {$z$};

\end{scope}
    \end{tikzpicture}
    \hfill
    \includegraphics[width=0.49\linewidth]
    {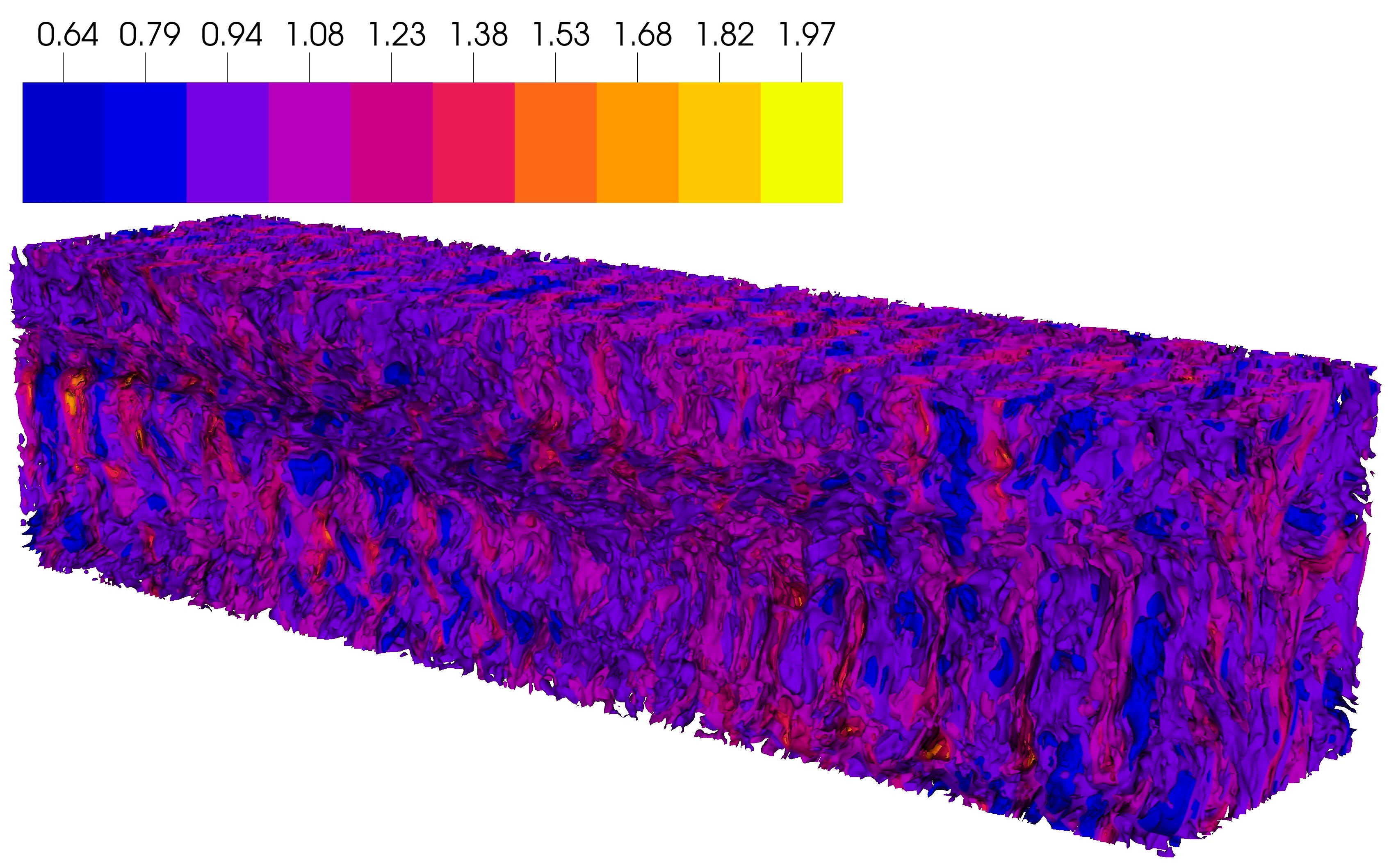}

    \caption{3D contour plots of the density $\rho$, 
    generated using VisIt. The left figure corresponds 
    to a time $(t-t_0)/\tau_A \approx 0.04$ before wave 
    injection and the right figure a time 
    $(t-t_0)/\tau_A \approx 0.7$ after wave injection. 
    Here for a run with $M_A \approx 0.12$ and $\eta=0.5$.}
    \label{fig:3D pdi1}
\end{figure*}

The ideal isothermal MHD equations are solved using \texttt{Athena++} code \citep{Stone2020} and are given by,
\begin{equation}
    \frac{\partial \rho}{\partial t}+\mathbf{\nabla} \cdot [\rho \mathbf{u}] =0,
\end{equation}
\begin{equation}
    \frac{\partial (\rho \mathbf{u})}{\partial t}+\mathbf{\nabla} \cdot [\rho \mathbf{u}\mathbf{u}-\mathbf{B} \mathbf{B}+P^*]=\mathbf{f}, 
\end{equation}
\begin{equation}
    \frac{\partial \mathbf{B} }{\partial t}-\mathbf{\nabla} \times (\mathbf{u} \times \mathbf{B})=0,
\end{equation}
where $P^*=P+\mathbf{B} \cdot  \mathbf{B} /2$ and $\mathbf{f}$ is the forcing term. Our computational domain as well as the initial conditions for decaying turbulence follows the earlier work by \citet{2015PhPl...22d2902M}.
The domain is a prolonged box with $\mathbf{B}=\mathrm{B}_0\mathbf{\hat{x}}$ and with a domain size of $L_x=8\pi$ and  $L_y=L_z=2\pi$.  The geometry of the simulation domain is  illustrated in \Cref{fig:3D pdi1}, where we plot the density $\rho$ before and after the onset of the PDI.

All of our simulations have a grid size of $1024\times256\times256$ and a time normalization by $\tau_A$, where $\tau_A=L_x/v_A$ is the Alfvén propagation time and $v_A$ is the Alfvén speed. The plasma beta is  $\beta=0.5$ for all simulations. Here we use two different setups. The decaying turbulence is generated by six oblique waves that are constructed and injected into positive and negative $x
$-direction. The construction of the waves is given by,

\begin{equation}
\begin{split}
    \delta \mathbf{B}_{\text{decaying}} = \sum_{i,j} \delta \mathrm{B}_{\text{decaying}} \cos\left(i k_x x + j k_z z + \phi_{i,j}\right)\mathbf{\hat{y}} \\ + 
    \sum_{k,l} \delta \mathrm{B}_{\text{decaying}} \cos\left(k k_x x + l k_z z + \phi_{k,l}\right)\mathbf{\hat{z}},
\end{split}
\end{equation}
where the corresponding velocity perturbations are given by the  Alfvénic relation $\delta \mathbf{v}_{\text{decaying}}=-\delta \mathbf{B}_{\text{decaying}}$.

For the forced turbulent runs we used an adapted version of 
\texttt{Athena++} driver. The original driver constructs the forcing using a Helmholtz decomposition as,
\begin{equation}
    \hat{f}=(1-\xi)f_{\text{comp}}+\xi f_{\text{sol}},
    \label{eqs: Helmholtz}
\end{equation}
where $f_{\text{comp}}$ and $f_{\text{sol}}$ are the compressive and solenoidal components, respectively. In order for the turbulence to match the decaying Alfvénic simulations, we want to avoid parallel fluctuations with respect to the magnetic field. To resolve this, we infer a new basis $\hat{e}$, which now takes the implemented background magnetic field into account, $\hat{e} = \hat{k} \times \hat{b}$. The new basis is then  given by $\hat{e}=(0,k_z,-k_y)$, which, in combination with setting $\xi=1$ in \Cref{eqs: Helmholtz} and projecting $f_{sol}$ onto the new basis, gives us an isotropic but solenoidal Alfvénic forcing,  $\hat{f}=(\hat{e}\cdot {f_{sol}})\hat{e}$. 

In our decaying simulations, the random density is $\delta \rho \sim 10^{-2}$. In the turbulent simulations no initial random seed is set. Instead, the small presence of slow modes naturally acts as a density seed and varies between $5 \times 10^{-3}$ to $1\times10^{-1}
$ for $M_A=0.1$ to $M_A=0.2$. The circulary polarized wave is similarly to \cite{Shi_Li_Xiao_Wang_2017} constructed as,
\begin{equation}
\begin{split}
    \delta \mathbf{B}_{\text{mother}} = \delta B \cos(4x)\mathbf{\hat{y}}+\delta B\sin(4x) \mathbf{\hat{z}}.
\end{split}
\end{equation}

\begin{figure}[h!]
    \centering
    \includegraphics[width=1\linewidth]{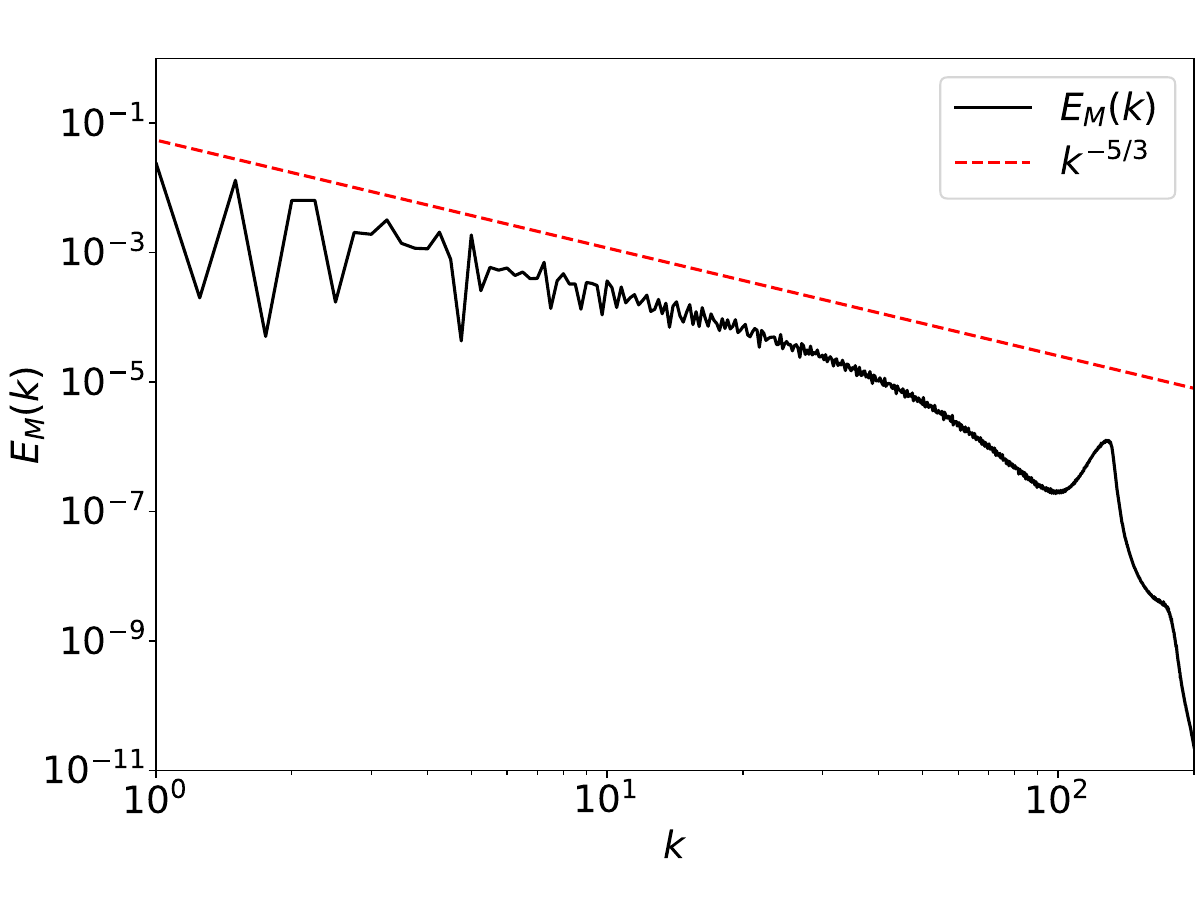}
    \caption{1D power spectrum density for driven Alfvénic turbulence with strength $M_A=0.2$ and  $\tau_A \approx 13 $. The red dashed reference line indicates a Kolmogorov  scaling of $k^{-5/3}.$  }
    \label{fig:1Dpsd}
\end{figure}

To identify the wave branches we infer Elsässer variables \citep{Elsasser_1950},
\begin{equation}
    \mathbf{z}^{\pm}=\mathbf{u}\pm \frac{\mathbf{B}}{\sqrt{\mu_0 \rho}}.
\end{equation}
Since we are using periodic boundary conditions, we expect the forward and backward propagating waves to preserve their corresponding propagation directions. Our focus is on the mother wave and its energy channels, therefore, we first need to construct the circular wave basis, which in our case is given by,
\begin{equation}
    \mathbf{b_{\text{circ}}=\hat{e}^*_{\text{circ}}}\cdot \delta\hat{\mathbf{b}}_{i,\text{mother}}(t),
\end{equation}
where $\hat{e}^*_{\text{circ}}= \sqrt{2}(\hat{y}+i\sigma \hat{z})$, and $\sigma$ is the parameter controlling the propagation direction. 
The total energy of the mother wave is then given by,
\begin{equation}
E_{\text{circ}}=\frac{\rho_0}{2} \lvert b_{\text{circ}} -v_{\text{circ}} \rvert ^2.
\end{equation}
The backward and forward compressive energy channels is given by,
\begin{equation}
    E_\text{back}=\frac{1}{4}\rho_0 \langle z_{\mathrm{b_y}}^2+ z_{\mathrm{b_z}}^2 \rangle,
\end{equation}

\begin{equation}
    E_\text{forward}=\frac{1}{4}\rho_0 \left\langle \left(\delta v_x+c_s\frac{\delta \rho}{{\rho_0}} \right)^2\right\rangle,
\end{equation}
respectively. Now, in order to compare the influence of the PDI on turbulent damping we need to compare the decay of the mother wave to the decay of the  the PDI decay channels.
 Here we have used the damping rate $\Gamma$, given by,
\begin{equation}
\Gamma \sim \sqrt{\frac{{k_x \epsilon}}{V_A}},
\end{equation}
Here, the cascade rate is given by  $\epsilon=v_{\text{inj}}^3 / L_{\text{MHD}}$ under Kolmogorov scaling, as shown below in \Cref{fig:1Dpsd}, where the magnetic power spectrum density $E_M$ is plotted versus the inverse length $k$. 

\section{Results and Discussions}

\subsection{Growth rates of PDI in Alfvénic Turbulence}

\begin{figure}[h!]
    \centering
    \includegraphics[width=1\linewidth]{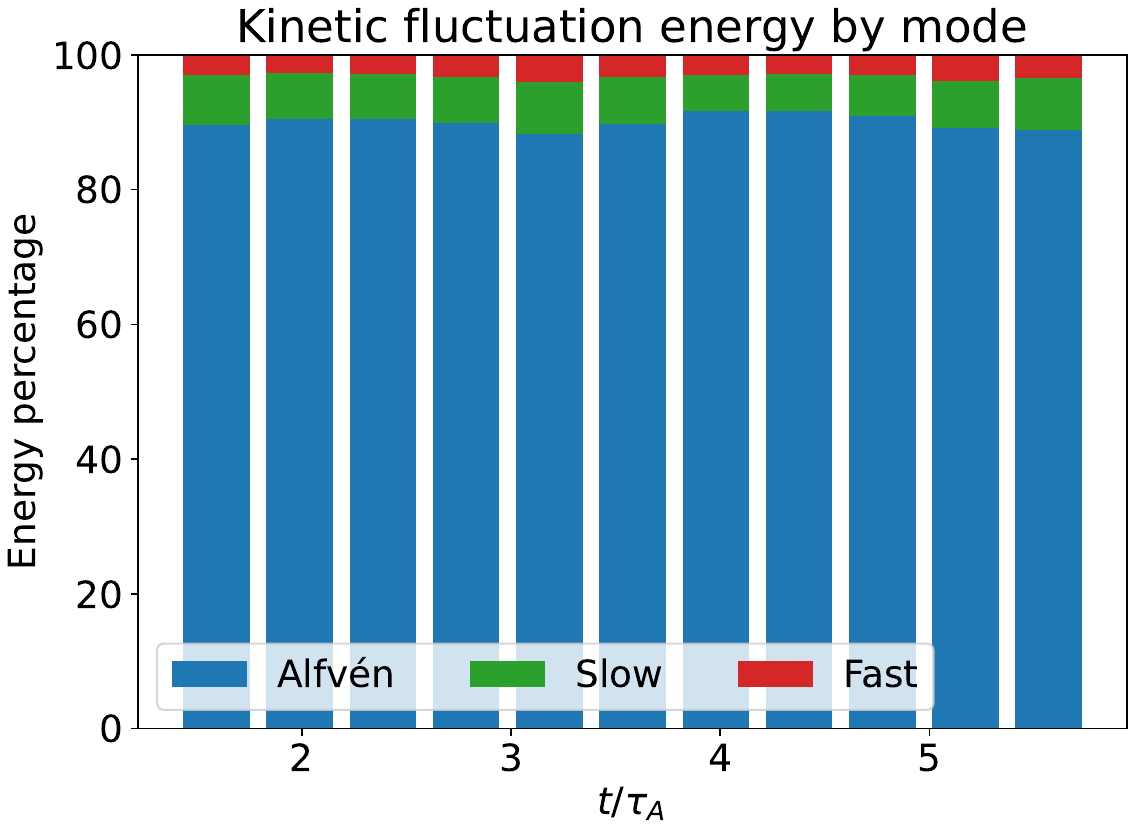}
    \caption{Kinetic energy evolution by mode for the decaying simulation, calculated for a time period of $t/\tau_A \approx 4$. Each bar represents the relative percentage of power in the simulation, normalized by the total energy. The Alfvénic contribution is indicated by blue, slow-modes by green and fast-modes by red.}
    \label{fig:decaying turb no wave}
\end{figure}

\begin{figure*}[t!]
    \centering
    \includegraphics[width=1\linewidth]{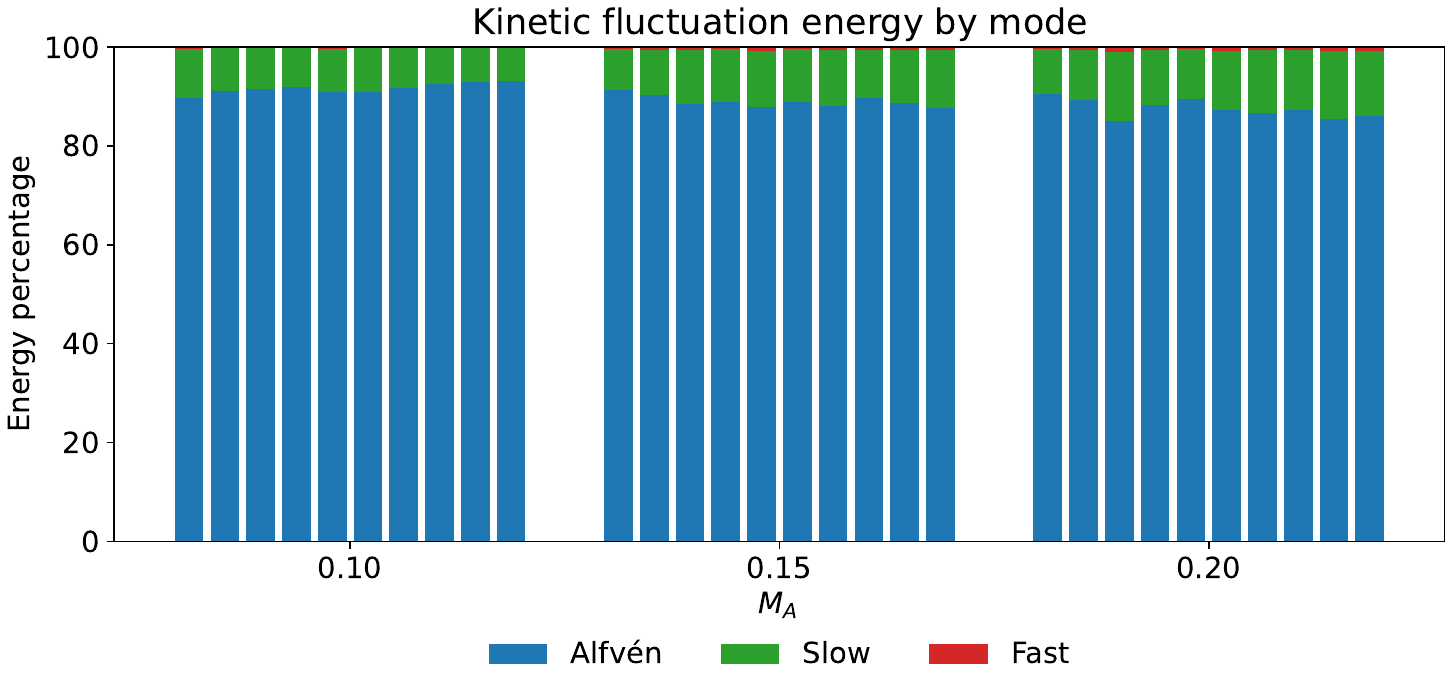}
    \caption{Kinetic energy evolution by mode for different values of the Alfvénic mach number. The time evolution represents an interval of $t/\tau_A \approx 4$ for all values of $M_A$. Each bar represents the relative percentage of power in the simulation, normalized by the total energy covering the same time range as shown in \Cref{fig:decaying turb no wave}.  The Alfvénic contribution is indicated by blue, slow-modes by green and fast-modes by red. }
    \label{fig:turbulence_nat_no_wave}
\end{figure*}

The growth rates of the PDI is given by the dispersion relation derived under the assumption of one dimensional limit \citep{1978ApJ...224.1013D,1978ApJ...219..700G},
\begin{equation}
\begin{split}
    \left(\omega^2-\alpha k^2\right)\left(({\omega+k}^2-4)\right)(\omega-k)= \\
    \eta^2 k^2(\omega^3+k\omega^2-3\omega+k).
\end{split}
\end{equation}
 Here, $\alpha=c_s^2/V_A^2=\beta/2$ and $\eta=\delta B/ B_0$ is the ratio of the wave amplitude to the background magnetic field.
In order to compare the decaying and forced turbulence simulations we need to make sure that the nature of the turbulence as well as its strength is in agreement. We  decompose the velocity field in accordance with \citet{Cho_Lazarian_2003}, hereafter CL03, which enables us assess the underlying characteristics of the turbulence. By first looking at the decomposition in the decaying simulations we see in \Cref{fig:decaying turb no wave} which shows the evolution of the modes decomposition, that it is predominantly Alfvénic in nature. Only a few percent of the turbulence is composed of slow and fast modes. This trend is evident in the forced simulations too. 
We see in \Cref{fig:turbulence_nat_no_wave}, that the turbulence is in  agreement with the decaying case, being mostly Alfvénic for all values of $M_A$.  

\begin{figure*}[h!]
    \centering
    \includegraphics[width=0.5\linewidth]{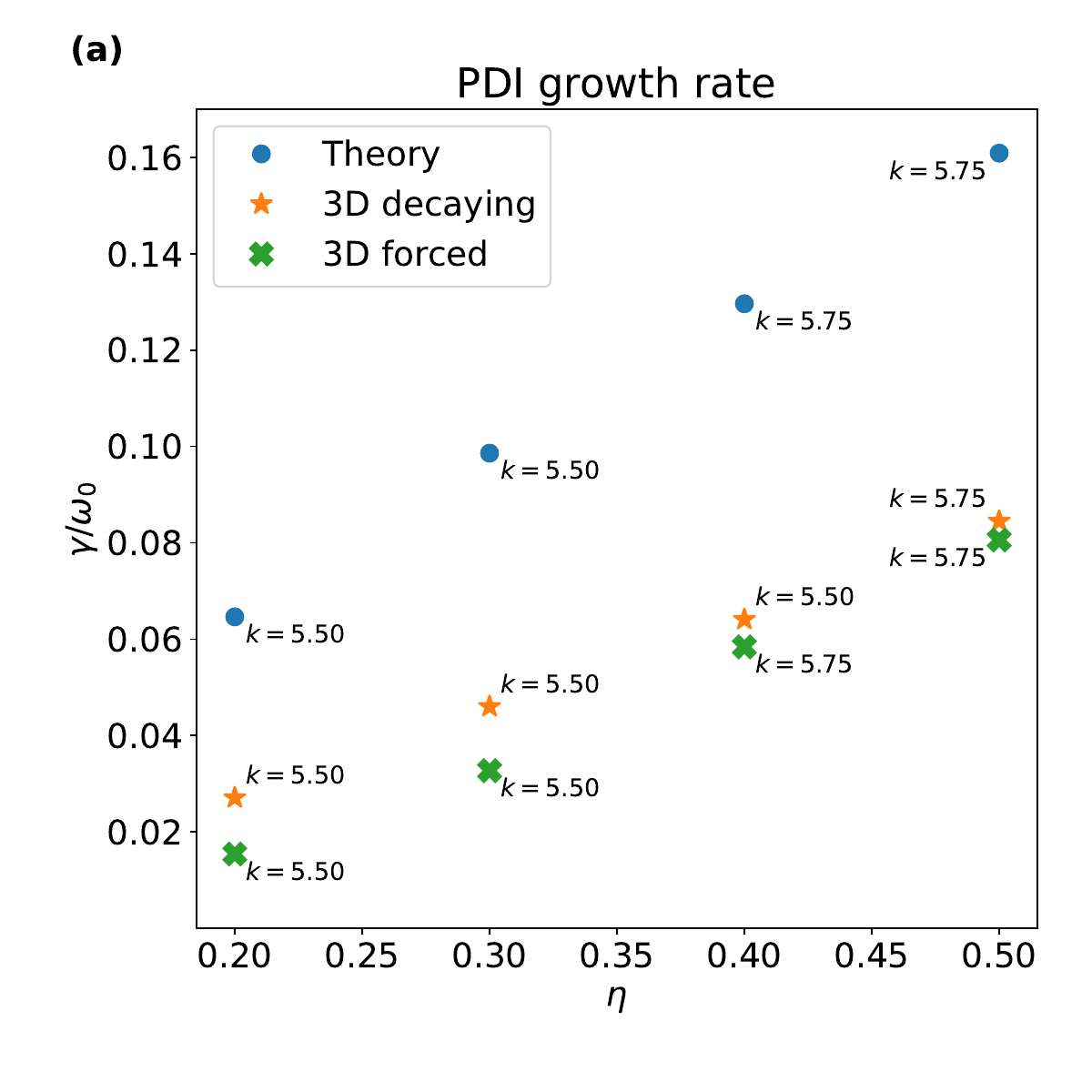}%
    \hfill
    \includegraphics[width=0.5\linewidth]{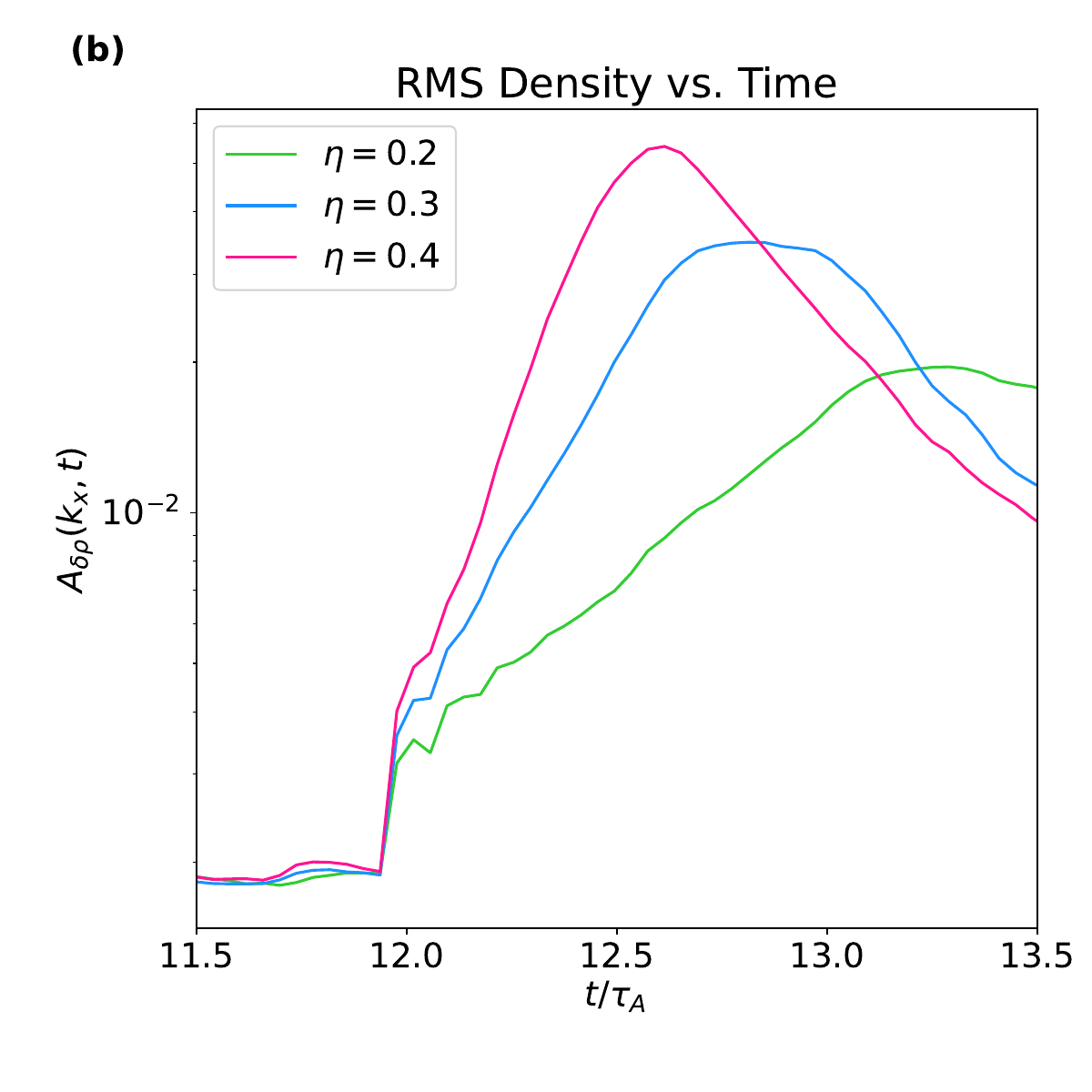}%
    \hfill

    \caption{ (a) Theoretically predicted growth rates vs. fitted growth rates  for decaying and forced simulations, with different values of the wave amplitude $\eta$ and  $\alpha=0.25$ for all runs. (b) Root mean square density projection of fastest growing modes for different wave amplitudes in $M_A \approx 0.1$. Green corresponds to an amplitude of $\eta=0.2$, blue to $\eta=0.3$ and pink $\eta=0.4$. }
    \label{fig:growth_rate_panel}
\end{figure*}

We start by looking at the comparison of the growth rates in the two cases. It was found that the presence of decaying turbulence causes the growth rate to be reduced by around $50\%$ \citep{Shi_Li_Xiao_Wang_2017}. Here, in forced turbulence, we similarly find that the PDI growth rate, of waves with an initial amplitude of $\eta= 0.5 $ in a turbulence level of $M_A \approx 0.1$, are reduced to about $50\%$ of the theoretically predicted values. This can be seen in \Cref{fig:growth_rate_panel} (a) which shows a comparison between the fastest theoretically predicted and simulated growth rates  against $\eta $, the wave amplitude. A comparison for the different growth rates can also be seen in \Cref{fig:growth_rate_panel} (b) where the RMS density amplitude ($A_{\delta \rho,\text{rms}}$) is plotted against time. 

\begin{figure*}[t!]
    \centering
    \includegraphics[width=0.5\linewidth]{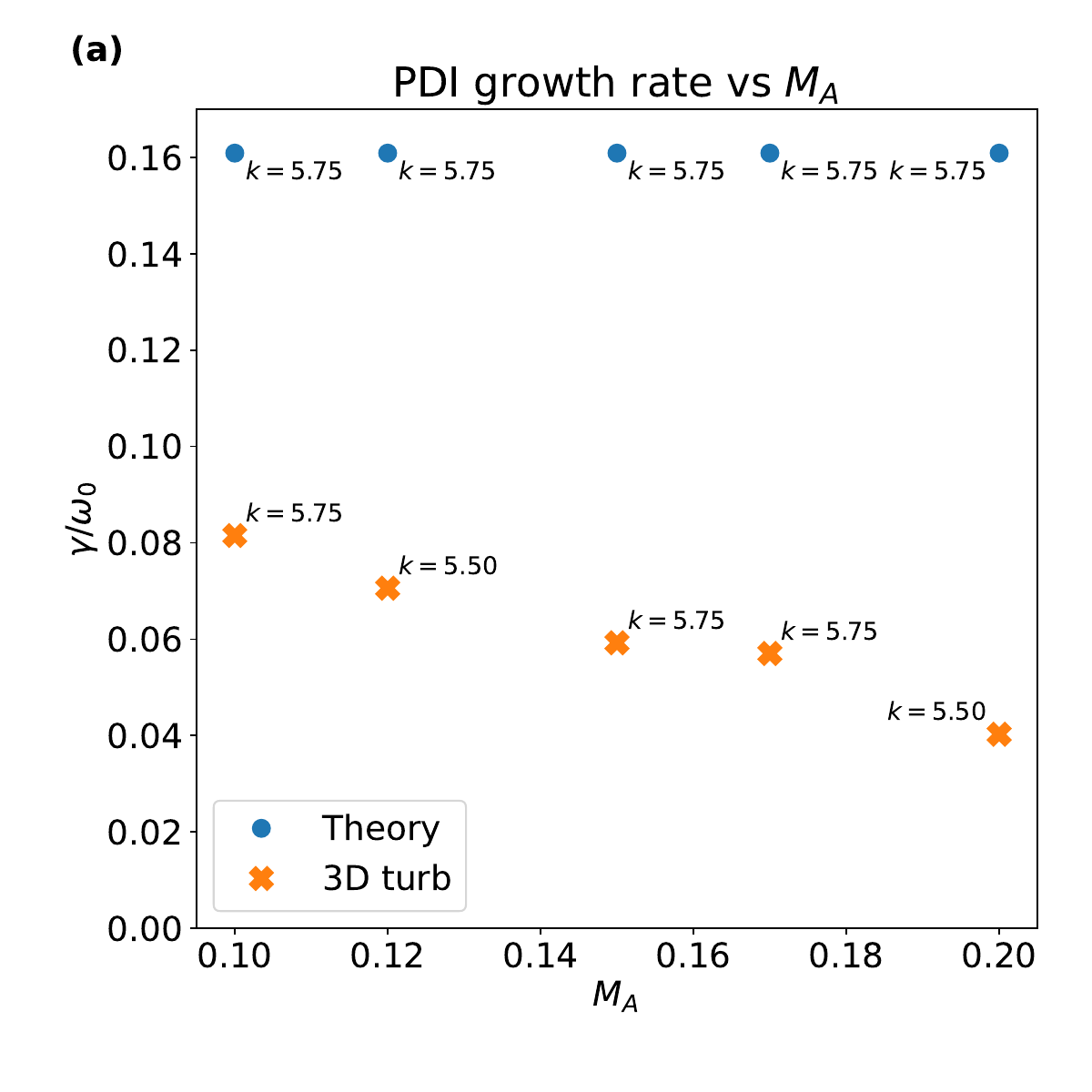}%
    \hfill
    \includegraphics[width=0.5\linewidth]{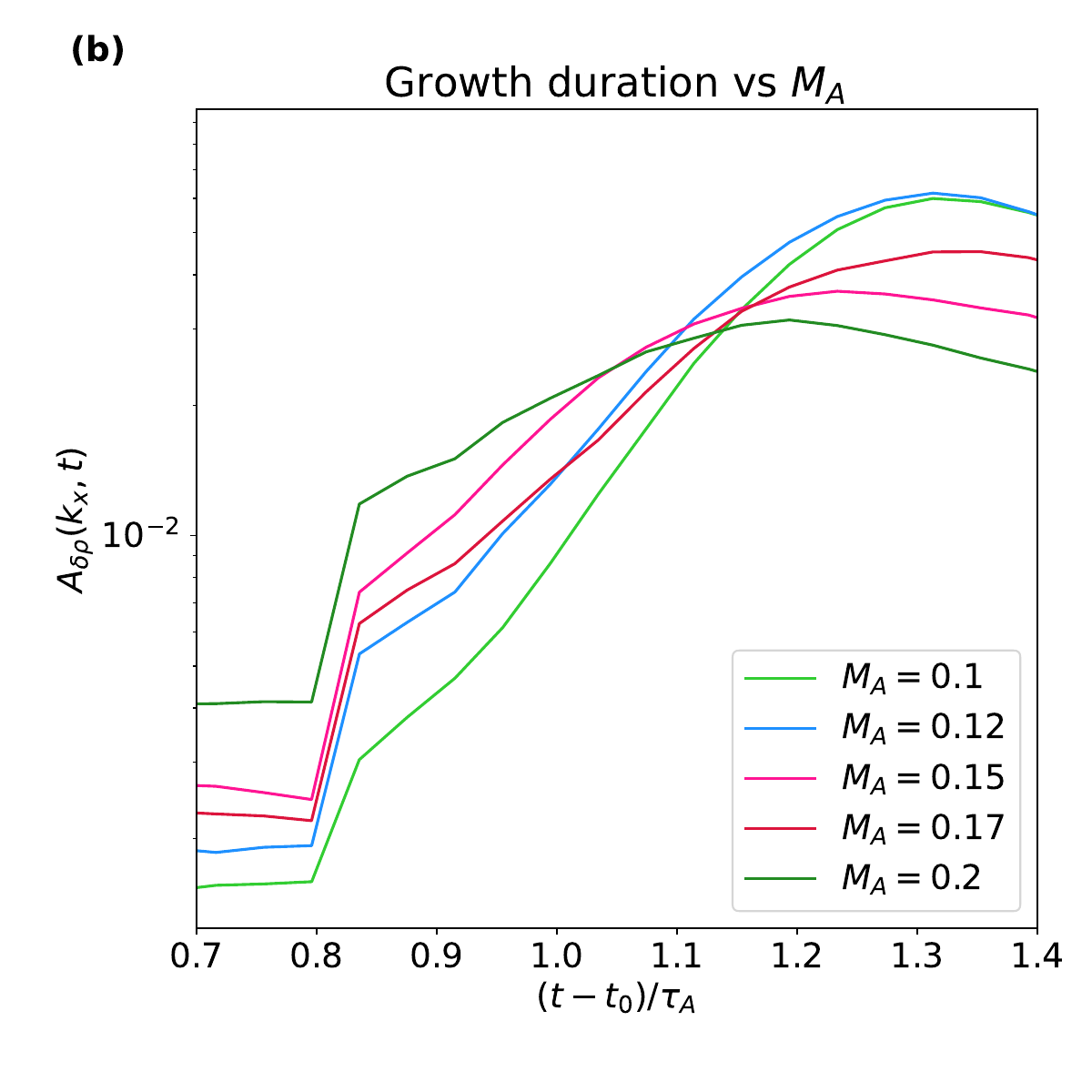}%
    \hfill
     \caption{(a) Theoretically predicted growth rates vs. fitted growth rates in different values of $M_A$, here for $\alpha=0.25$ and $\eta=0.5$. (b) Root mean square density projection of fastest growing modes for different values of $M_A$, all with $\eta=0.5.$  The growth rates are normalized by the injected mother-wave $\omega_0.$}
     \label{fig:Ma_vs_growth}
 \end{figure*}

We also quantified the decrease in growth duration as well as the reduced growth rates in turbulence with different levels. An equal amplitude wave is injected into turbulence with varying strengths, ranging from $M_A = 0.1$ to $M_A = 0.2$. \Cref{fig:Ma_vs_growth} (a), shows the growth rate dependence on $M_A$. It is clear that the growth rate decreases almost linearly with increasing levels of $M_A$. We see that an injected wave of amplitude $\eta=0.5$ decreases to $\sim 75\%$ of the theoretically predicted value for $M_A\approx 0.2$.
Because of the decreasing time duration of growth, 
it is difficult to obtain a representative fit of the growth rate, evident in \Cref{fig:Ma_vs_growth} (b). Here, the duration of the growth phase is reduced to approximately $0.16~\tau_A$ for $M_A \approx 0.2$ and is expected to decrease for even higher values of Alfvénic Mach numbers.

\subsection{Competition between Turbulent Damping and PDI of Injected Alfvén Waves}

\begin{figure*}[t!]
    \centering
    \includegraphics[width=0.33\linewidth]{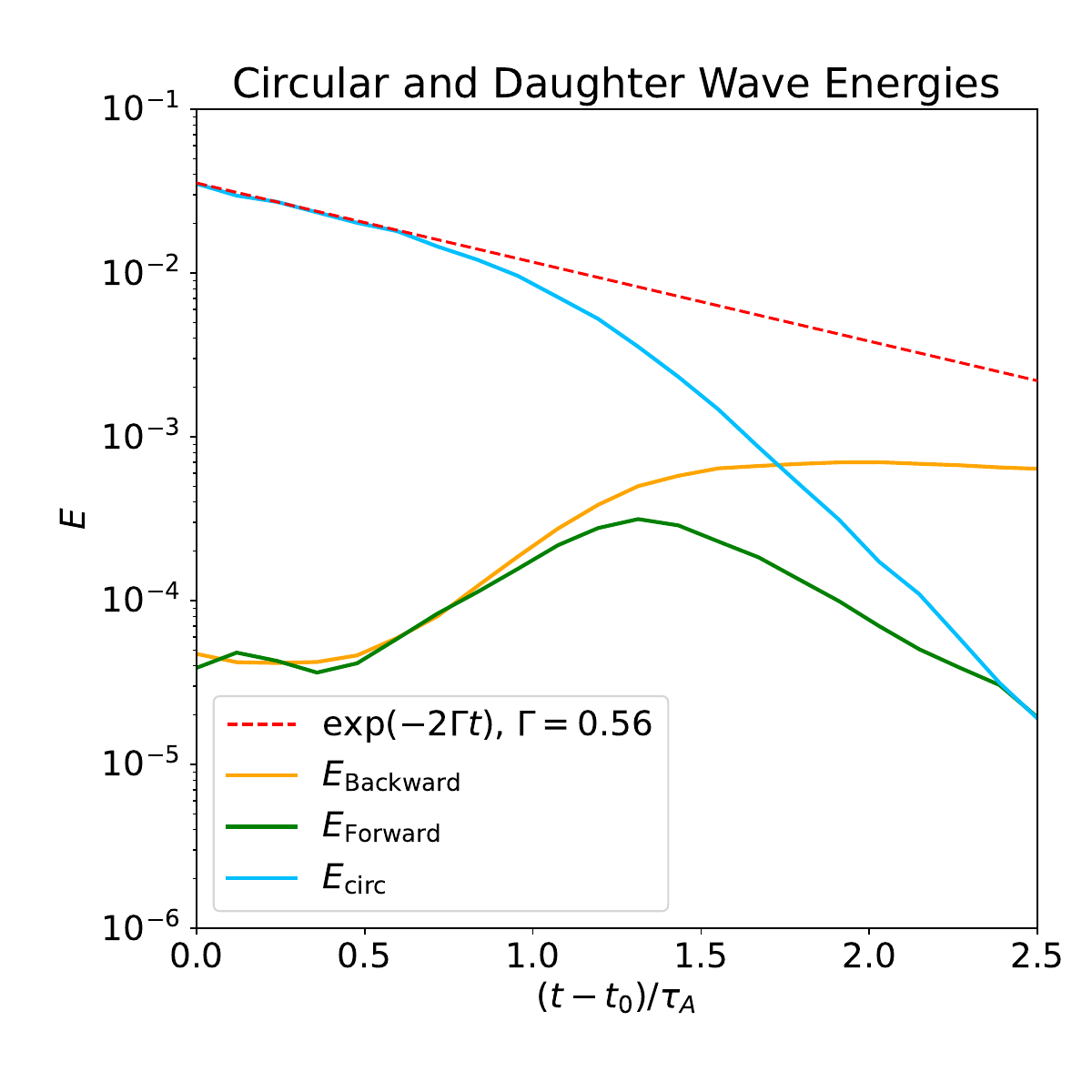}%
    \hfill
    \includegraphics[width=0.33\linewidth]{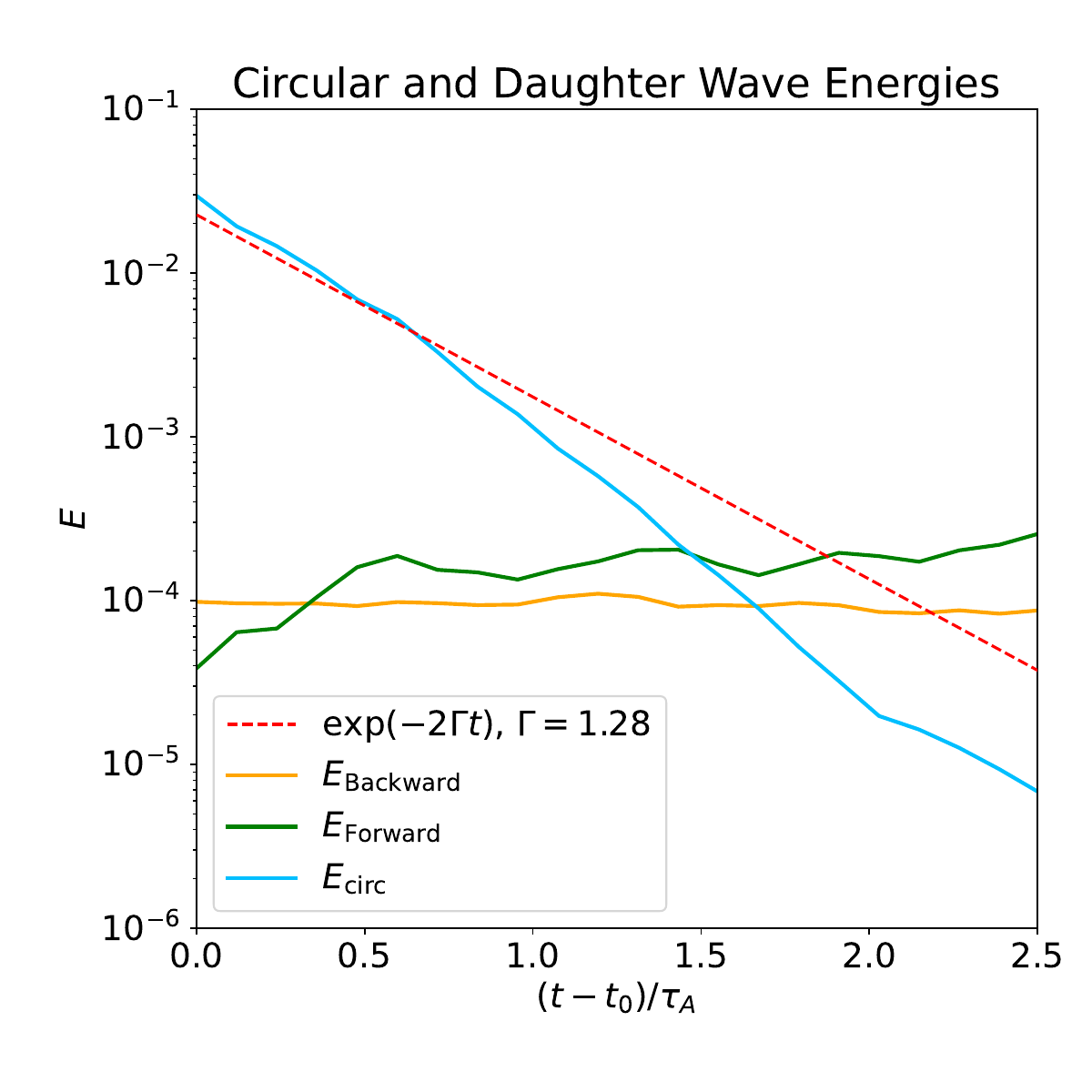}%
    \hfill
    \includegraphics[width=0.33\linewidth]{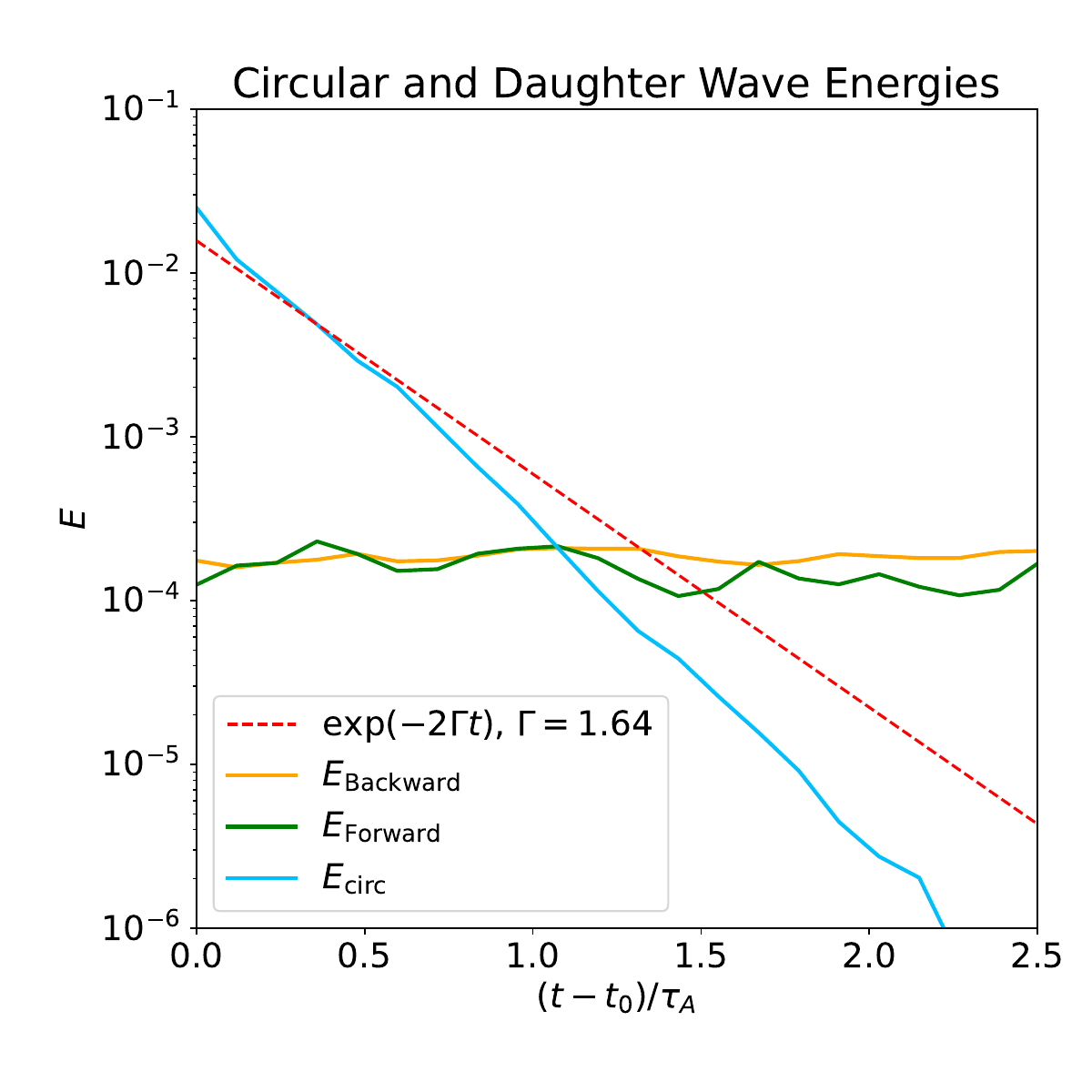}
    \caption{Energy evolution of the mother-wave and the daughter-waves in different turbulent environments. The left panel corresponds to $M_A\approx 0.1$, the middle panel to $M_A\approx 0.15$ and right panel to $M_A\approx 0.2$. Solid lines are representing the circular wave and the daughter contributions. The mother-wave is indicated by blue, the backward Alfvénic waves by orange and the forward compressive waves by green. The red dashed lines indicates the theoretically predicted damping rates. Here $\Gamma$ has the unit of inverse time $1/\tau_A$.}
    \label{fig:wave_damp}
\end{figure*}

Here we investigate the effects of the PDI on waves. It is plausible that both the energy redistribution of the PDI and the possible reconfiguration of the turbulence influences the damping. The damping of Alfvén waves, due to turbulence has been known and studied for a long time \citep{Yan_Lazarian_2002, Farmer_Goldreich_2004, Beresnyak_Lazarian_2008}, it is however unclear how the PDI affects the damping.  We can see below in \Cref{fig:wave_damp} that the influence of the PDI on wave damping is very dependent on the level of turbulence. In the first figure, for $M_A=0.1$, we see how the mother wave initially follows the theoretically predicted turbulent damping rate. However, after losing half an order of magnitude in energy, this trend shifts. After around $1~\tau_A$, the energy channels of the daughter waves have grown sufficiently and start to drain the mother wave.
Here, there is clearly a contribution from the PDI in the energy redistribution. Therefore, in this regime, the PDI contributes to wave damping. This is different already for $M_A \approx 0.15$, which can be seen in the middle panel and where the wave has lost around one order of magnitude in energy, in approximately $0.7 ~\tau_A$ after wave injection. We can also see that the daughter waves exhibit substantially reduced growth and are composed mostly of noise from the turbulent background. We see that the energy transfer has almost no influence on the mother wave. The trend continues as expected for $M_A \approx 0.2$, where the energies from the daughter channels indicate no growth or energy exchange, despite the fact that the PDI is still excited, as evident from \Cref{fig:Ma_vs_growth}.

The extent of energy transfer decreases as the turbulence increases. This is because the instability itself and its growth are successively damped by turbulence and hence limits the PDI's influence on the mother wave.
Therefore, the PDI only contributes to turbulent wave damping in low $M_A$ turbulence.

\subsection{Effect of PDI on Background Turbulence}
\begin{figure*}[htbp]
    \centering

    \includegraphics[width=\textwidth]
    {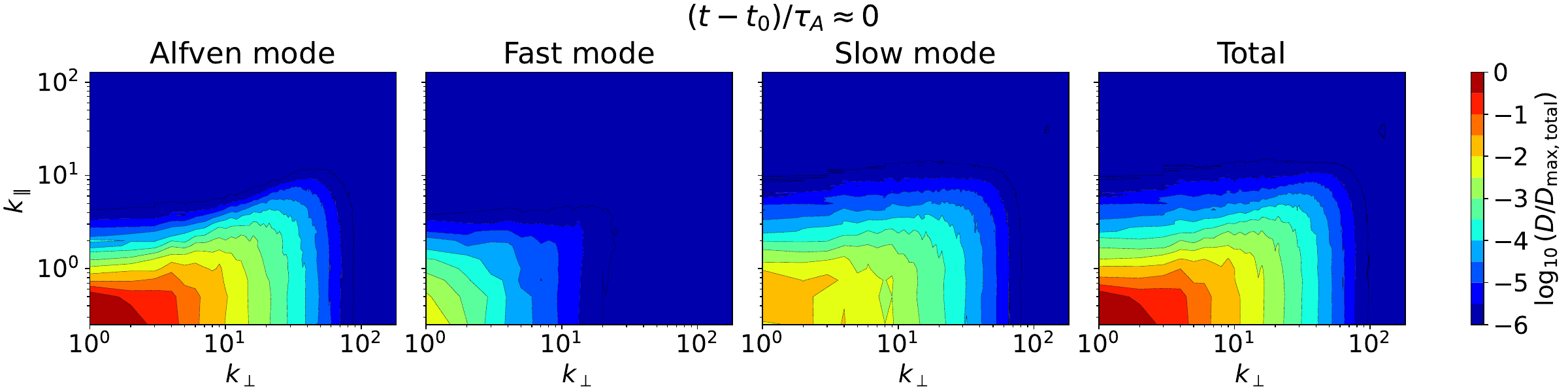}

    \vspace{0.3cm}

    \includegraphics[width=\textwidth]
    {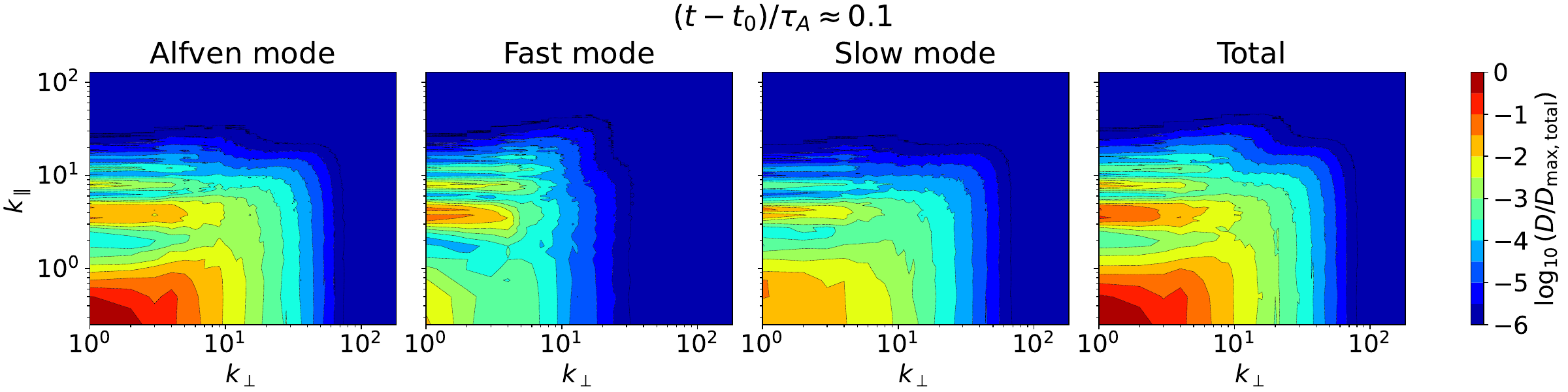}

    \vspace{0.3cm}

    \includegraphics[width=\textwidth]
    {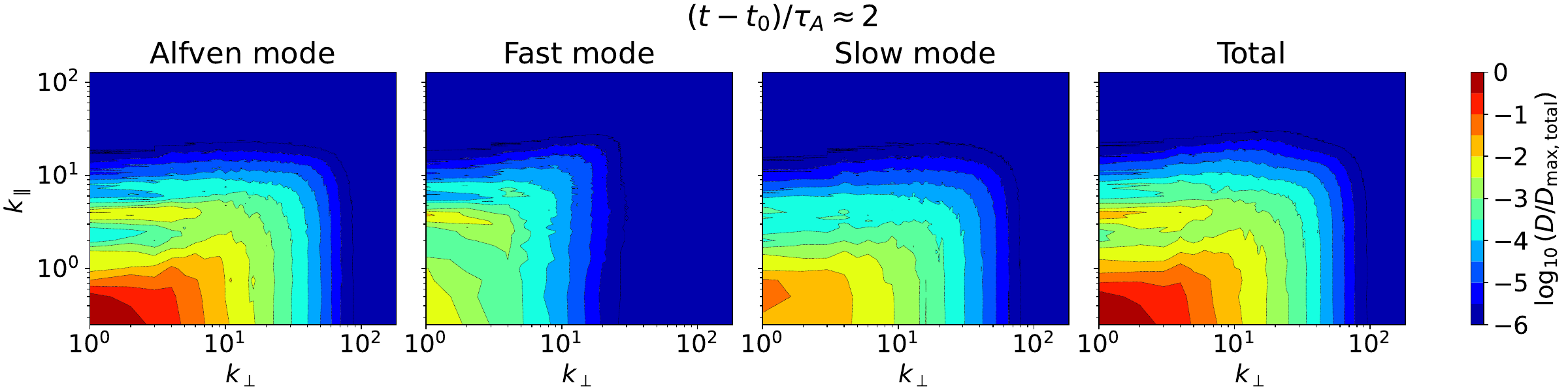}

    \vspace{0.3cm}

    \includegraphics[width=\textwidth]
    {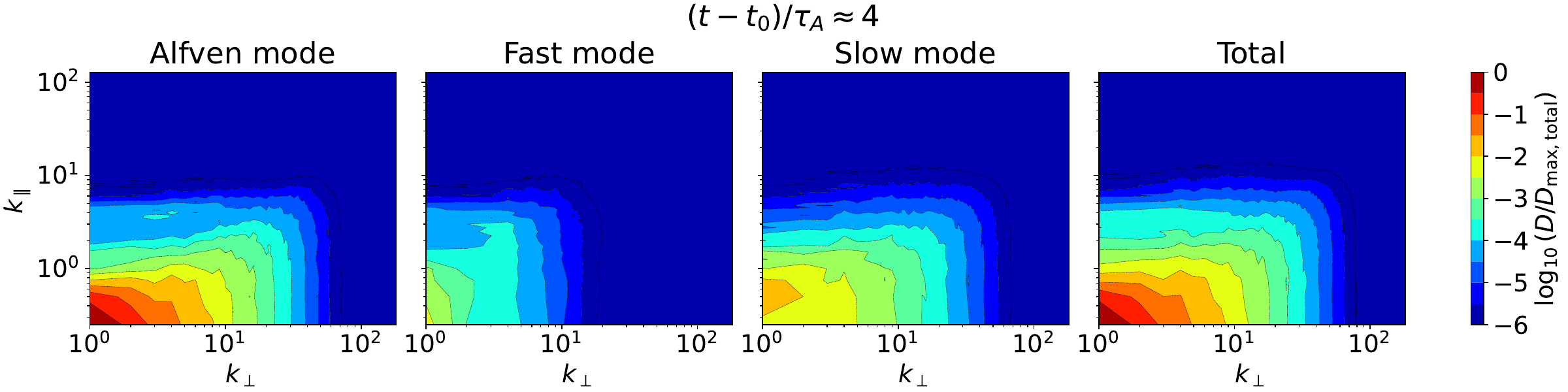}

    \caption{Normalized power spectral density of
    $\log_{10}(D/D_{\max})$ in the
    $(k_\perp, k_\parallel)$ plane of kinetic energy
    distribution between modes and with a binning of
    ($513 \times 182$ bins). The snapshots and their
    corresponding times are (a) $0~\tau_A$,
    (b) $0.1~\tau_A$, (c) $2~\tau_A$ and
    (d) $4~\tau_A$ after wave injection.}

    \label{fig:psd_a}
\end{figure*}

Since the PDI acts as a generator of slow modes, it could also act as a seed to modify turbulence by modes conversion, through nonlinear interactions \citep{PhysRevLett.88.245001,Cho_Lazarian_2003,PhysRevX.10.031021, Pavaskar_Yuen_Yan_Malik_2024}. The turbulence is as already shown in \Cref{fig:turbulence_nat_no_wave} initially Alfv\'enic. This is also evident from the first panel in \Cref{fig:psd_a} which shows the evolution of two-dimensional wavenumber distribution before wave injection, at a time $(t-t_0)/\tau_A \approx 0$. Here we plot $D/D_{\text{max}}$, which is given by,

\begin{equation}
    D(k_{\parallel,i}, k_{\perp,j})=\frac{1}{\Delta k_\parallel\Delta k_\perp} \sum_{\bm{k}} P(\bm{k}),
\end{equation}
where $P(\bm{k}) =\lvert \hat{v}(k)\cdot \xi_i \rvert $, in line with CL03 decomposition. It is then normalized by the sum $D_{\text{max}}=D_{\text{tot}}(k_{\parallel,i}, k_{\perp,j})$. 

\begin{figure*}[t!]
    \centering

    \includegraphics[width=\textwidth]
    {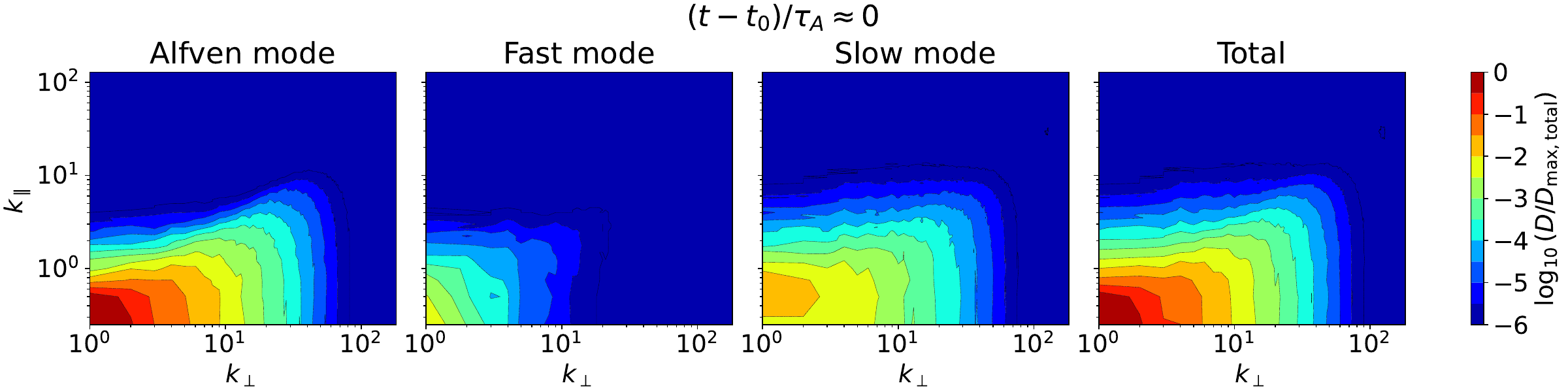}

    \vspace{0.3cm}

    \includegraphics[width=\textwidth]
    {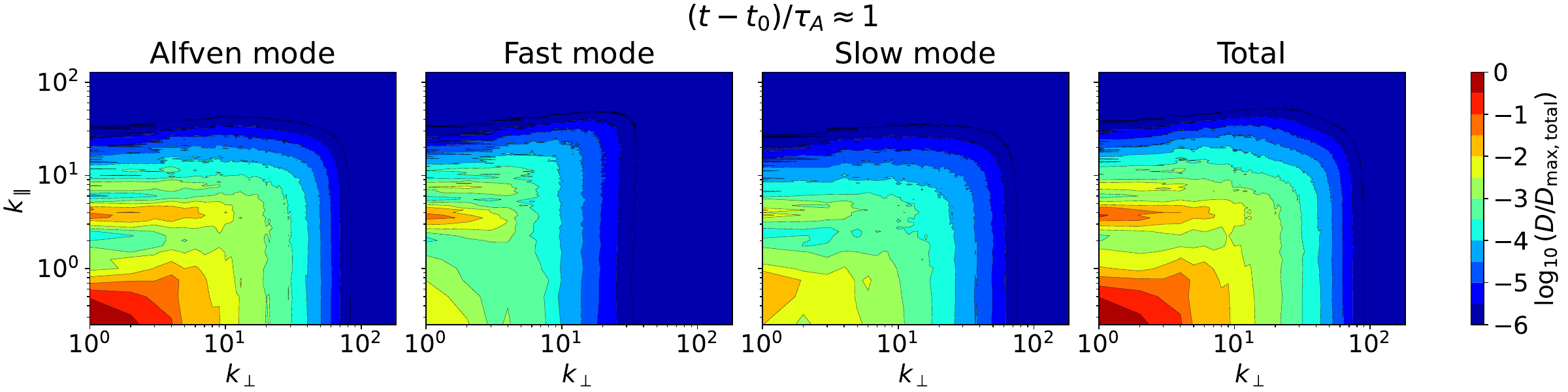}

    \vspace{0.3cm}

    \includegraphics[width=\textwidth]
    {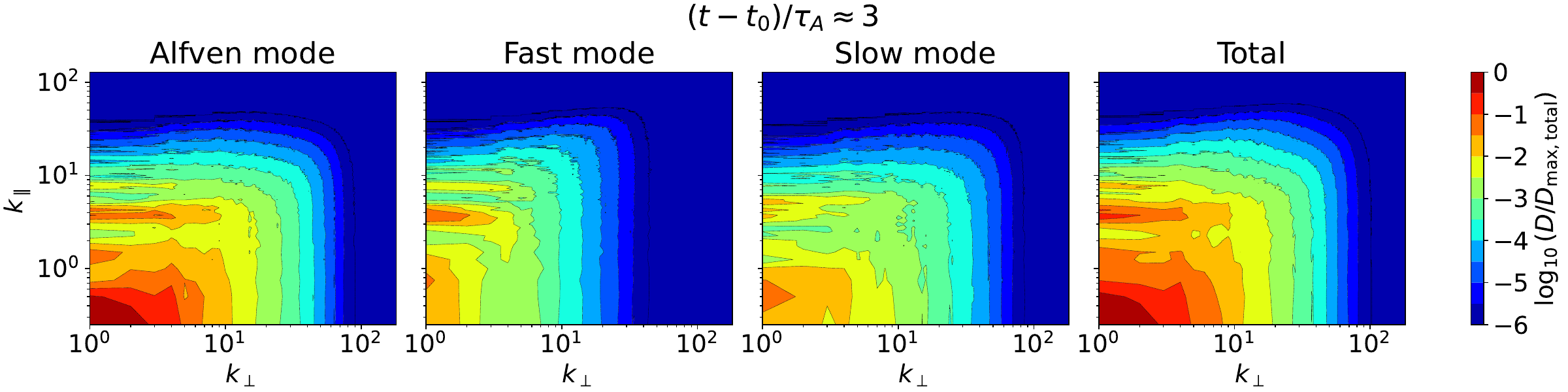}

    \vspace{0.3cm}

    \includegraphics[width=\textwidth]
    {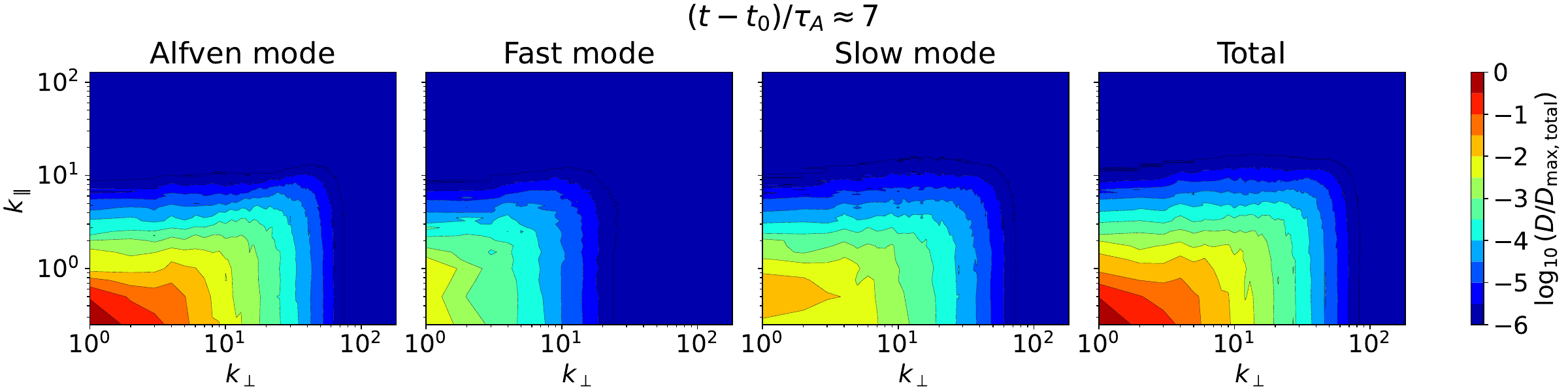}

    \caption{Normalized power spectral density of
    $\log_{10}(D/D_{\max})$ in the
    $(k_\perp, k_\parallel)$ plane of kinetic energy
    distribution between modes and with a binning of
    ($513 \times 182$ bins). The corresponding times
    are (a) $0~\tau_A$, (b) $1~\tau_A$,
    (c) $3~\tau_A$ and (d) $7~\tau_A$,
    after the first wave injection.}

    \label{fig:psd_many}
\end{figure*}

Now, after injecting the wave, we see around $(t-t_0)/\tau_A \approx 0.1$ how the PDI decays into the daughter modes. We can also see that there is more fast mode energy. Here, the fast mode energy should be interpreted with caution as the Alfvénic and fast modes are degenerate for parallel propagating waves.
From the third panel, at later times when the energy channels of the forward and backward propagating daughter waves peak, around $(t-t_0)/\tau_A \approx 1.5 - 2$, we also see that the slow mode distribution has moved to lower wavenumbers, implying a possible inverse cascade \citep{Zanna_Velli_Londrillo_2001} and \citep{Chandran_2018}. In real astrophysical environments, 
waves can also be injected continuously, e.g., generated by streaming cosmic rays from the source \citep{Kulsrud1969, Farmer_Goldreich_2004, Yan2012}. It is therefore intriguing to know what happens to the background turbulence after continuous wave injections. We can get an understanding of this effect by re-injecting 10 circularly polarized waves at an interval of $t/\tau_A \approx 0.4 $. The two middle-panels of \Cref{fig:psd_many} illustrate how the waves during a period of $2~\tau_A$ reconfigures the turbulence. There is both an increase in slow and fast mode power, along with indications of an inverse cascade in this regime as well. The fast mode energy present in the third panel is not a consequence of degeneracy, as the large structures are well beyond the degeneracy regime. The generation of fast modes is not necessarily an effect of the PDI, since the wave modes are oblique. It is therefore most probable that these structures arise as a consequence of non-linear effects with the turbulent background.
At $4~\tau_A$ after the last wave injection, the turbulence is back to being Alfvén dominated, as expected. The effect of the PDI on the turbulent background is also evident from the change in density in \Cref{fig:3D pdi1}, where we present contour plots of the density $\rho$ before and after the instability sets in.

The generation of compressible modes has important implications for cosmic rays. As demonstrated by previous studies, mirror/transit time damping interaction is indispensable to confine particles, particular at large pitch angles, including $90^\circ$ \citep{Felice2001, Yan2008, Maiti2022, Yan_Zhao_Zhang2026, YanK2026}.

\section{Conclusions}

In this paper the principal findings can be summarized as follows:
\bigskip

(i) PDI in low turbulence can contribute to the damping, but that it is subdominant to that of turbulent wave damping in turbulence on the order of $M_A \approx 0.15$ or higher.

(ii) Turbulent damping of the mother-wave limits the energy transfer of the PDI to the daughter waves, leading to a reduced growth rate in forced turbulence, similar to previous decaying simulations the reduced growth rate. For instance, the growth rate of waves with amplitude $\eta = 0.5$, in $M_A \approx 0.2$, is damped to up to $75\%$ of the theoretically predicted value. Furthermore, the duration of the growth is also shrunk, to as low as $0.16 ~\tau_A$.

(iii)
We report, for the first time, substantial production of fast modes alongside slow modes through  the interaction of the PDI with background turbulence, with important implications for cosmic ray transport.

\bigskip

\begin{acknowledgments}
We gratefully acknowledge the computing
time granted by the Resource Allocation Board and provided
on the supercomputer Lise and Emmy at NHR@ZIB and
NHR@Göttingen as part of the NHR infrastructure. under the project bbp00090 (2026). We also thank Chuanpeng Hou for helpful discussions and suggestions. We acknowledge the use of ChatGPT and Claude to assist with code revisions.

\end{acknowledgments}

\bibliography{references}{}
\bibliographystyle{aasjournalv7}

\end{document}